# Comparative study of high-temperature He irradiation effects in WTaCrV refractory high entropy alloy and tungsten

D. Kalita[1,*], K. Mulewska[1], M. Fedorov[1], G. Schoumacher[1], B. Tyburska-Pueschel[2,3], F.J. Dominguez-Gutierrez[1], I. Jóźwik[1]

[1] NOMATEN Centre of Excellence, National Centre for Nuclear Research, 05-400 Otwock, Poland

[2] Dutch Institute for Fundamental Energy Research, 5612 AJ Eindhoven, The Netherlands

[3] Department of Materials Science and Engineering, Delft University of Technology, Mekelweg 2, 2628 CD, Delft, The Netherlands

[*] Corresponding author. e-mail address: Damian.Kalita@ncbj.gov.pl

## Abstract

Understanding irradiation-induced defect evolution at elevated temperatures is essential for assessing the irradiation resistance of refractory high-entropy alloys for fusion applications. In this work, the irradiation response of tungsten and a near-equiatomic WTaCrV alloy was investigated under 2.5 MeV He-irradiation at 800 and 1000°C. In WTaCrV, increasing He fluence at 800°C resulted in gradual bubble growth while the bubbles remained isolated. In contrast, irradiation at 1000°C promoted extensive bubble coalescence, leading to the formation of large faceted bubbles and elongated cavities. Under the same conditions, W exhibited only fine, isolated He bubbles. The evolution of irradiation-induced dislocation structures showed an opposite trend. In W, increasing temperature and He fluence promoted the evolution of fine dislocation loops into larger and interconnected structures. In WTaCrV, dislocation remained predominantly localized around the damage peak, with fine $1/2<111>$ loops dominating and an increased contribution of $<100>$ loops at 1000 °C. Molecular dynamics simulations revealed distinct residual defect configurations and showed that chemical complexity modifies the spatial distribution and clustering of irradiation-induced defects. These results demonstrate the enhanced resistance of WTaCrV to the formation of extended dislocation structures; however, pronounced He bubble coarsening at elevated temperatures raises concerns regarding its long-term resistance to He-induced damage.

# 1. Introduction

The development of structural materials capable of operating under the extremely harsh conditions of next-generation nuclear reactors remains one of the major challenges in modern materials science. This challenge is particularly critical for plasma-facing components (PFCs) in future fusion reactors, where materials are simultaneously exposed to high temperatures, intense neutron irradiation, and continuous implantation of hydrogen isotopes and helium generated by the deuterium-tritium fusion reaction [1][2]. Under these conditions, the accumulation and evolution of irradiation-induced defects largely determine the long-term performance of plasma-facing materials by promoting hardening, embrittlement, swelling, and surface degradation [3]. Consequently, controlling defect evolution has emerged as a key strategy in the design of next-generation fusion materials.

Among the various degradation mechanisms observable in the fusion environment, He-induced damage is particularly detrimental [4][5]. Owing to its extremely low solubility in metals, implanted He readily interacts with irradiation-generated vacancies, leading to the formation of helium-vacancy complexes that progressively evolve into He-bubbles [6]. Their subsequent growth and coalescence may result in surface blistering, fuzz formation, grain boundary weakening and severe degradation of mechanical properties [7][8]. Since these processes directly affect both the microstructural and mechanical stability of plasma-facing components as well as plasma purity, understanding the mechanisms governing He accumulation and bubble evolution is essential for designing materials with enhanced resistance to He-induced damage.

Tungsten remains the reference plasma-facing material because it uniquely combines a high melting temperature, excellent thermal conductivity, low sputtering yield and limited tritium retention [5]. These advantages have led to the selection of tungsten as the plasma-facing material for ITER and established it as the reference material for the development of future fusion reactor concepts [4]. Nevertheless, its irradiation tolerance remains one of its principal limitations [9]. Under irradiation, continuously generated vacancies and self-interstitial atoms evolve into extended defects, whereas implanted helium stabilizes vacancy clusters and promotes bubble nucleation and growth [10]. These processes ultimately result in irradiation hardening, embrittlement and microstructural degradation, significantly limiting the service lifetime of tungsten-based plasma-facing components [11]. Although considerable efforts have been devoted to optimizing tungsten through alloying, microstructural refinement and composite design, achieving a substantial improvement in irradiation resistance without compromising other functional properties remains a significant challenge.

An alternative strategy that has attracted growing attention in recent years is the use of high-entropy alloys (HEAs), a class of concentrated solid-solution alloys (CSAs) characterized by high chemical complexity. Their exceptional performance is generally attributed to the high chemical complexity arising from the random arrangement of multiple principal elements, which produces significant fluctuations in the local atomic environment. The resulting heterogeneous defect energy landscape modifies point-defect migration and interaction, promoting vacancy-interstitial recombination while suppressing the formation of extended irradiation defects [12][13]. As a result, numerous refractory HEAs have exhibited remarkable resistance to irradiation-induced microstructural degradation [14][15].

Among refractory HEAs, the equimolar WTaCrV alloy is particularly attractive because it combines high chemical complexity with a composition consisting exclusively of low-activation refractory elements. Previous studies have demonstrated excellent phase stability, remarkable resistance to irradiation-induced defect accumulation and limited irradiation hardening in this alloy under both heavy-ion and helium irradiation conditions [14][16]. Furthermore, recent investigations revealed significantly reduced helium bubble growth compared with conventional tungsten, suggesting that chemical complexity fundamentally modifies helium transport and defect evolution [17]. Despite these encouraging observations, the mechanisms responsible for the improved irradiation performance have not yet been fully established.

More importantly, most previous studies have focused exclusively on the irradiation response of refractory HEAs without directly comparing their behavior with that of tungsten, the current reference plasma-facing material. Consequently, the actual contribution of chemical complexity to irradiation tolerance remains difficult to quantify. A direct comparison between tungsten and the investigated HEA under the same irradiation conditions is therefore essential to isolate the influence of chemical complexity on microstructural evolution and the resulting mechanical response. In the present work, tungsten and equimolar WTaCrV alloy were subjected to identical $He^+$ ion irradiation conditions in order to directly compare their irradiation response. Particular attention was devoted to the formation and evolution of irradiation-induced defects, He bubble characteristics and irradiation-induced changes in nanomechanical properties. By correlating the microstructural observations with mechanical behavior, this study aims to provide new insights into the role of chemical complexity as a design strategy for improving the irradiation tolerance of refractory plasma-facing materials.

# 2. Experimental

## 2.1. Material fabrication and ion irradiation

The equimolar quaternary WTaCrV alloy was fabricated by arc melting high-purity elemental W, Ta, Cr, and V granules (purity > 99.99 wt.%). Melting was carried out using an Arc Melter AM 200 (Edmund Bühler GmbH) equipped with a water-cooled copper hearth. The process was performed under a 5N-purity Ar atmosphere, which was further purified by melting a titanium getter prior to alloy preparation. To ensure chemical homogeneity, the alloy was remelted ten times, resulting in a final ingot with a mass of approximately 30 g. Subsequently, the material was vacuum annealed at 1600 °C for 96 h to further improve its chemical homogeneity. Commercially pure tungsten (BIMOTECH, bar with a purity of >99.95 wt.%) was used as the reference material throughout this study. The tungsten was subjected to the same annealing treatment as the WTaCrV alloy, resulting in the formation of large grains with sizes on the millimeter scale.

The studied materials were irradiated with 2.5 MeV $He^+$ ions at the Dutch Institute for Fundamental Energy Research (DIFFER), Eindhoven, The Netherlands, using a High Voltage Engineering (HVE) Singletron ion accelerator. The ion beam was defocused to ensure uniform irradiation of the samples. An ion flux of $1 \times 10^{13}$ $cm^{-2}$ $s^{-1}$ was used for all irradiations. Two He-ion fluences, $1 \times 10^{16}$ and $5 \times 10^{16}$ $cm^{-2}$, were applied. Irradiations were performed at 800°C and 1000°C, with the sample temperature maintained within ±10°C of the nominal irradiation temperature. The temperature was monitored using a thermocouple positioned at the rear surface of the sample and an infrared camera. The irradiation chamber was maintained at a pressure of approximately $10^{-6}$ mbar. Figure 1 presents the calculated displacement damage and He concentration profiles for both W and the WTaCrV HEA following irradiation to a fluence of $5 \times 10^{16}$ $cm^{-2}$.

The simulations were performed using the Stopping and Range of Ions in Matter (SRIM) software [18] in the Quick Calculation (Q-C) mode [19]. The displacements per atom (dpa) values were calculated according to the method proposed by Stoller et al. [20]. To ensure sufficient statistical accuracy, 20000 incident ions were simulated. The WTaCrV alloy was modeled as an equimolar solid solution, with the constituent elements randomly distributed throughout the matrix. The displacement threshold energies used in the simulations were 90 eV for W, 90 eV for Ta, 40 eV for Cr, and 40 eV for V [21]. For the WTaCrV HEA, a theoretical mass density of 12.3 g $cm^{-3}$ and an atomic density of $6.3 \times 10^{22}$ atoms $cm^{-3}$, as calculated by SRIM, were used.

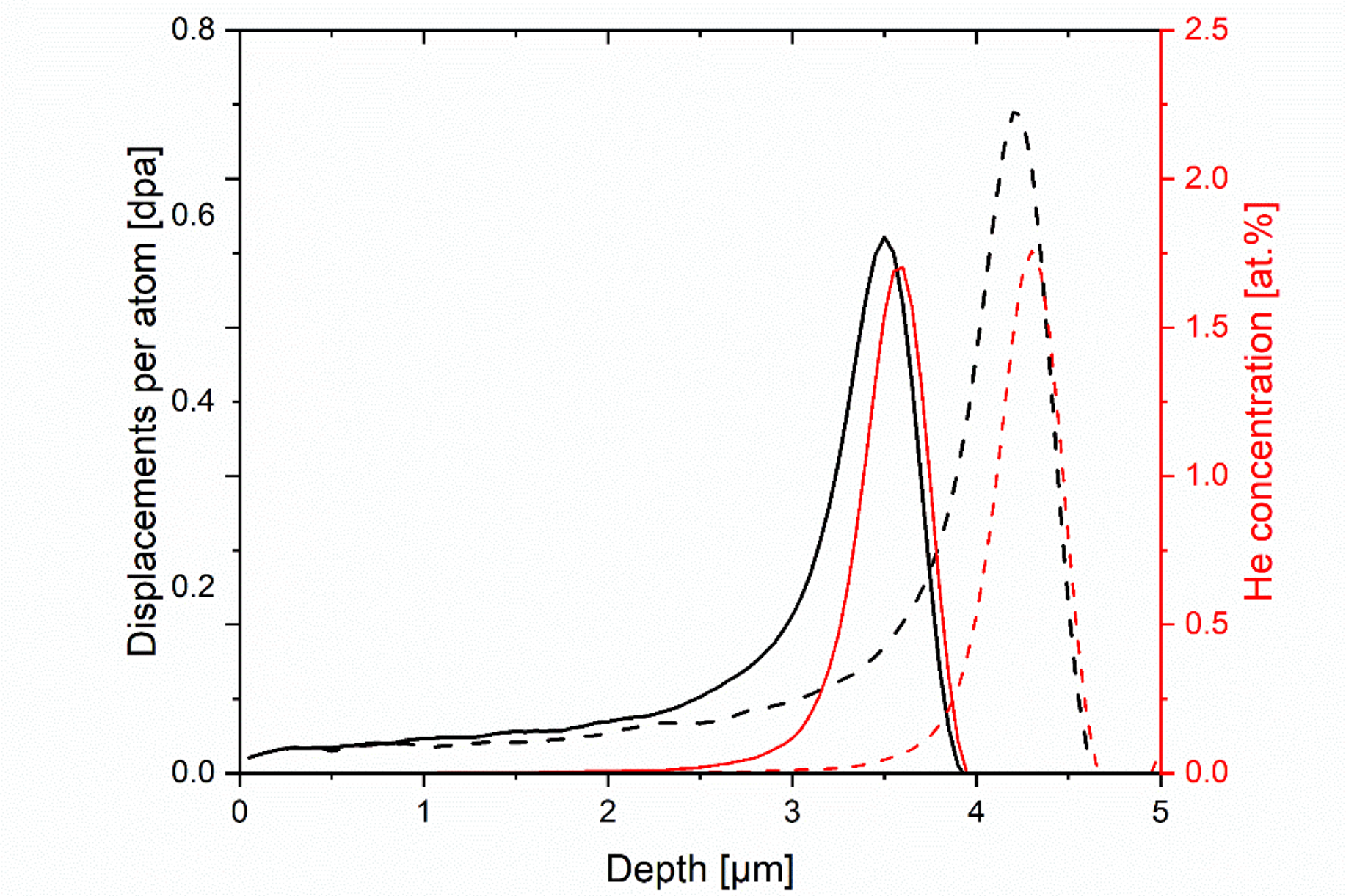

**Fig. 1.** Simulated displacements per atom (dpa) and He concentration profiles for the irradiated W (continuous lines) and quaternary WTaCrV alloy (dashed lines).

**Table 1.** Displacements per atom (dpa) and He concentration at the peak for the studied materials after He irradiation, in relation to the applied irradiation conditions.

| Material | Fluence | dpa | He concertation [at.%] |
| --- | --- | --- | --- |
| **W** | $1 \times 10^{16}$ $cm^{-2}$ | 0.12 | 0.36 |
| | $5 \times 10^{16}$ $cm^{-2}$ | 0.60 | 1.80 |
| **WTaCrV** | $1 \times 10^{16}$ $cm^{-2}$ | 0.15 | 0.37 |
| | $5 \times 10^{16}$ $cm^{-2}$ | 0.74 | 1.87 |

## 2.2. Material characterization

The microstructure of the irradiated samples was characterized using a JEOL JEM-F200 transmission electron microscope (TEM) equipped with a dual silicon drift detector (SDD) energy-dispersive X-ray spectroscopy (EDS) system. Scanning electron microscopy (SEM) investigations were performed using a Thermo Fisher Scientific Helios 5 UX microscope equipped with an EDAX Octane Elite Plus energy-dispersive X-ray spectroscopy (EDS) system and an EDAX Velocity electron backscatter diffraction (EBSD) detector. Cross-sectional TEM specimens were prepared by the focused ion beam (FIB) lift-out technique using a Thermo Fisher Scientific Helios 5 UX dual-beam scanning electron microscope equipped with a Phoenix $Ga^+$ ion column. To minimize the influence of $Ga^+$ implantation during specimen preparation, the ion beam energy was gradually reduced to 2 keV in the final FIB milling step. Final polishing was subsequently performed using a Gatan PIPS II Precision Ion Polishing System with $Ar^+$ ions at accelerating voltages of 2 and 1 kV.

The nanomechanical response of the implanted materials was measured using a NanoTest Vantage System (Micro Materials Ltd.) equipped with a Berkovich diamond indenter. Before testing, the indenter area function (DAF) was calibrated using fused silica. Measurements were performed in single-force mode at maximum loads ranging from 5 to 100 mN. For loads of 5-18 mN, the loading, holding, and unloading times were 10, 3, and 5 s, respectively. For loads of 21-100 mN, these times were 20, 3, and 10 s, respectively. The maximum indentation depths ranged from approximately 100 to 600 nm. Twenty indents were performed at each load, with a spacing of 20 μm. Nanohardness was determined from the load–displacement curves using the Oliver-Pharr method [22].

### 3.3. Computational Methods

All MD simulations were performed using the Large-scale Atomic/Molecular Massively Parallel Simulator (LAMMPS). Interatomic interactions were described using a recently developed machine-learning interatomic potential based on the tabulated implementation of a low-dimensional Gaussian Approximation Potential (tabGAP), consistent with our previous work. The use of the same interatomic description for both simulation strategies enable a direct comparison between the primary cascade response and the longer-term accumulation of irradiation-induced defects. For the high-energy cascade simulations, the initial pure W structure was constructed from a body-centered cubic (bcc) tungsten unit cell with a lattice parameter of 3.16 Å. For the simulations discussed here, a supercell was generated by replicating the unit cell 120 × 121 × 122 times along the Cartesian directions, resulting in a system containing approximately 3.54 million atoms. The corresponding WTaCrV configuration was generated from the bcc reference structure by randomly replacing 75% of the W atoms with Ta, Cr, and V in equal proportions, producing an equiatomic W-Ta-Cr-V solid solution while retaining the underlying bcc lattice. The initial lattice parameter was selected to approximate the average lattice spacing of the multicomponent alloy, after which the chemically disordered configuration was relaxed to account for local lattice distortions associated with the different atomic species. Before irradiation, the structures were energy minimized using the FIRE (Fast Inertial Relaxation Engine) algorithm and subsequently equilibrated at the target temperature. Simulations were carried out at room temperature, approximately 300 K, and at 1000 °C (1273 K). Temperature equilibration was performed prior to initiation of the collision cascade in order to establish homogeneous thermal conditions throughout the simulation cell. A collision cascade was initiated by selecting a primary knock-on atom close to the center of the simulation cell and assigning it a kinetic energy of 50 keV. To avoid introducing a systematic crystallographic bias, the initial recoil direction was varied between independent simulations. Ten statistically independent cascade simulations were performed for each investigated material and temperature using different PKA directions. During the ballistic and thermal-spike stages, a variable integration time step ranging from approximately $10^{-5}$ to 1 fs was applied. The maximum displacement of an atom within a single integration step was restricted to 0.02 Å, enabling the high-energy collision sequence to be resolved accurately. A 5 Å-thick boundary region was coupled to a thermostat to dissipate cascade-generated pressure waves and to suppress artificial reflection of energy from the simulation boundaries. Following dissipation of the thermal spike, the residual damage morphology was analyzed to compare the spatial extension and localization of defects in W and WTaCrV.

The overlapping-cascade simulations were performed independently using a smaller simulation volume in order to enable a sufficiently large number of successive irradiation events to be followed and thus reproduce cumulative radiation damage. The initial sample was based on a defect-free bcc structure oriented along the [100] crystallographic direction. The simulation domain was initially generated from a conventional bcc W unit cell with a lattice parameter of 0.316 nm and replicated 40 × 41 × 42 times along the $x$, $y$, and $z$ directions, producing a system containing more than $2.5 \times 10^5$ atoms. Pure W and chemically disordered equiatomic WTaCrV cells were prepared following the same general structural procedure used for the high-energy cascade calculations. Prior to irradiation, each configuration was relaxed using the FIRE minimization algorithm to remove residual atomic forces and obtain a mechanically stable local minimum. Energy minimization continued using stringent convergence criteria for the atomic forces and total energy. The relaxed systems were subsequently equilibrated at either 300 K or 1273 K before the first irradiation event. Successive displacement cascades were generated by selecting an atom within the simulation volume as the PKA and assigning it a kinetic energy of 5 keV. The initial recoil velocity was defined as $v_i = (v^{,} \sin\theta^{\,,} \cos\phi \;\; v \sin\theta \sin\phi \;\; v \cos\theta)$, where $v$ is the magnitude of the velocity corresponding to the prescribed PKA energy. The recoil directions were sampled isotropically over the full solid angle in order to prevent preferential irradiation along specific crystallographic directions. The polar angle was generated according to $\theta = \arccos(1 - 2\xi_1)$, where $\xi_1$ is a uniformly distributed random number in the interval [0,1], while the azimuthal angle $\phi$ was sampled uniformly between 0 and $2\pi$. This procedure provides a statistically uniform distribution of PKA directions over the irradiation sequence. Each 5 keV cascade was allowed to evolve for approximately 20 ps, covering the ballistic phase, development of the thermal spike, and the principal period of defect production and recombination. This was followed by an additional relaxation period of approximately 10 ps. During this stage, residual cascade energy was dissipated, and the system was allowed to recover toward its target thermodynamic state before initiation of the subsequent PKA event. The next cascade was introduced only after the previous thermal spike had completely decayed and the system had returned close to thermal equilibrium. This procedure is important because simultaneous or artificially overlapping thermal spikes would result in unrealistically high local temperatures and could substantially modify defect recombination and clustering kinetics. Radiation damage accumulation was simulated by repeating this procedure sequentially within the same simulation cell. Because each new cascade interacted with defects remaining from preceding events, the simulations reproduced the progressive build-up of irradiation-induced damage rather than the response of an initially defect-free crystal to an isolated recoil. The accumulated irradiation exposure was subsequently expressed in terms of dpa, allowing the evolution of the defect population to be examined as a function of increasing damage level. In particular, the analysis focused on the formation and evolution of vacancies and vacancy clusters, void-like structures, self-interstitial defects, and irradiation-induced dislocations. Periodic boundary conditions were applied to the simulation cell, and the cell dimensions were selected and validated to minimize artificial interactions between an individual cascade and its periodic images. Attention was given to ensuring that the spatial extent of the collision cascade remained sufficiently small relative to the simulation domain. Consequently, the progressive interaction between defects resulted from the deliberately imposed sequence of irradiation events rather than numerical self-interaction across periodic boundaries.

Post-processing and structural analysis were performed using OVITO. Irradiation-induced dislocation structures were identified using the Dislocation Extraction Algorithm (DXA), while complementary local-structure and defect analyses were used to follow the development of vacancy-type and interstitial-type defects and their clustering during successive cascades. For the high-energy simulations, the local crystallographic environment and atomic shear strain were additionally analyzed to visualize the spatial extent of residual cascade damage and distinguish compact damage regions from more widely distributed subcascade structures. The combination of the two simulation strategies therefore provides complementary information on irradiation damage evolution. The 50 keV calculations characterize the primary cascade morphology and the intrinsic tendency of W and WTaCrV to spatially redistribute or localize irradiation-induced defects, whereas the sequential 5 keV calculations address the cumulative evolution of those defects with increasing dpa. Performing both sets of calculations at room temperature and 1000 °C additionally enables the influence of thermally activated defect mobility to be separated from the intrinsic effect of chemical complexity. Together, these simulations provide an atomistic framework for interpreting the experimentally observed differences between pure W and WTaCrV, including defect localization, dislocation evolution, vacancy accumulation, and the development of void-like irradiation damage.

## 3. Results

### 3.1. Characterization of the as-fabricated WTaCrV HEA

Fig. 2(a) presents a SEM-BSE image of the as-fabricated WTaCrV HEA together with the corresponding EDS elemental maps. The elemental maps demonstrate a homogeneous spatial distribution of W, Ta, Cr, and V throughout the matrix, with no apparent microscale chemical segregation. Quantitative EDS analysis (Table 2) revealed a slight enrichment in V, with a concentration of approximately 33 at.%, whereas W, Ta, and Cr were present at concentrations of approximately 22–23 at.%. In addition, localized porosity, visible as dark contrast features in the SEM-BSE image, was observed preferentially within the regions corresponding to the former interdendritic areas. The EBSD analysis (Fig. 2(b)) revealed an equiaxed grain structure with an average grain size of 130 ± 70 µm. No preferential crystallographic texture was identified, indicating a largely random grain orientation after the homogenization. TEM characterization of the pristine material (Fig. 2(c)) confirmed a single-phase BCC solid-solution structure. The corresponding selective area electron diffraction (SAED) pattern contained only reflections associated with the BCC lattice, with no additional reflections indicative of secondary phases.

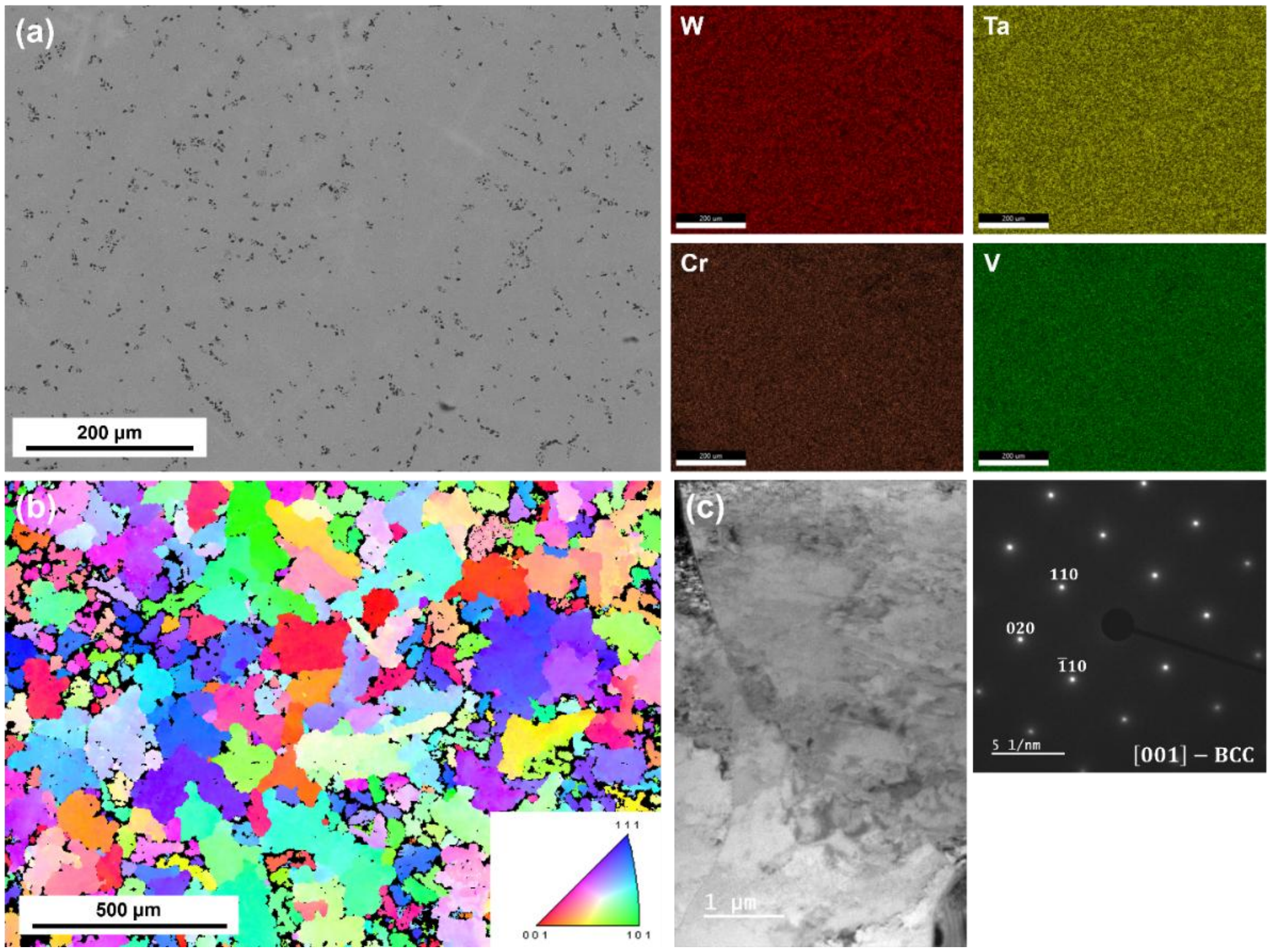

**Fig. 2.** SEM-BSE image of the as-fabricated WTaCrV alloy with the corresponding EDS elemental maps (a), EBSD orientation map (b), and TEM image of the matrix with the corresponding SAED pattern (c).

**Table 2.** Chemical composition of the as-fabricated WTaCrV HEA determined by EDS analysis.

| Element | W | Ta | Cr | V |
| --- | --- | --- | --- | --- |
| Concentration [at.%] | 22 ± 2 | 23 ± 1 | 22 ± 2 | 33 ± 1 |

### 3.2. He bubbles formation

Figure 3 presents a series of bright-field (BF) TEM images acquired for the He-irradiated materials. The images were obtained from the He-peak region under overfocus conditions (-2 µm), in which He bubbles are visible as bright contrast features. Figures 3(a-d) show the vicinity of the He-peak region in WTaCrV HEA irradiated under various conditions, whereas Figure 3(e) provides a comparison with W irradiated at 1000 °C to a fluence of $5×10^{16}$ $cm^{-2}$. Figures 3(f-j) present higher-magnification images of the He bubbles in the He-peak region. It is clearly observed that He irradiation leads to the formation of nanometric He bubbles in both investigated materials. However, the resulting bubble microstructure strongly depends on both the material and the irradiation conditions. A quantitative description is provided in Figure 4, which shows the variation in bubble size and density as a function of depth.

As shown in Fig. 3(a), irradiation of the WTaCrV HEA at 800°C to a fluence of $1×10^{16}$ $cm^{-2}$ results in the formation of fine, uniformly distributed nanometric He bubbles localized within a region extending from approximately 3 to 5 µm below the surface. This distribution is consistent with the He concentration profile calculated using SRIM (Fig. 1). As shown in Fig. 4(a), the average bubble size gradually increases with depth, from approximately 3 nm at a depth of 3 µm to about 4.5 nm in the He-peak region. This increase in bubble size is accompanied by an increase in bubble density, which reaches its maximum in the He-peak region. Increasing the fluence to $5×10^{16}$ $cm^{-2}$ at 800°C results in a further increase in the average bubble size, particularly in the He-peak region, where the average bubble size increases from approximately 4.5 to 5.8 nm. This growth is accompanied by a decrease in bubble density in the same region, as shown in Fig. 4(b). Despite these changes, the bubbles remain predominantly isolated, with no apparent evidence of significant agglomeration.

Increasing the irradiation temperature to 1000°C does not result in significant changes in the He bubble distribution at a fluence of $1×10^{16}$ $cm^{-2}$. The resulting bubble microstructure remains similar to that observed at 800°C, consisting of isolated nanometric bubbles with an average size of approximately 4 nm. In contrast, at the higher fluence of $5×10^{16}$ $cm^{-2}$, corresponding to a peak He concentration of approximately 1.87 at.%, pronounced bubble agglomeration is observed. The bubble density in the region above the He-peak region is substantially lower than that observed at the lower fluence (Fig. 4(b)), while the average bubble size increases to approximately 5 - 7 nm within the region extending from 2.5 to 3.5 µm below the surface. More pronounced microstructural changes are observed in the He-peak region, where large bubble agglomerates are formed. As shown in Figs. 3(d) and 3(i), both large, faceted bubbles, reaching sizes of up to approximately 20 nm, and elongated agglomerates oriented parallel to the surface are observed. These agglomerates, with widths reaching several hundred nanometers, are attributed to the coalescence of smaller bubbles formed during irradiation.

Figures 3(e) and 2(j) provide a direct comparison with W irradiated under the same conditions (1000 °C, $5×10^{16}$ $cm^{-2}$). In contrast to WTaCrV, He bubbles in W remain predominantly isolated, with no evidence of large agglomerates under these conditions. The observed microstructure is similar to that of WTaCrV at lower fluence; however, the bubbles are smaller, with an average size of approximately 3 nm. Furthermore, bubbles are distributed throughout the entire depth of the implanted layer, with the highest number density located in the He-peak region. For clarity, only a representative example of the microstructure for W is shown in Figure 3. However, for other irradiation conditions, the bubble microstructure is very similar, differing primarily in bubble number density and, to a lesser extent, in size.

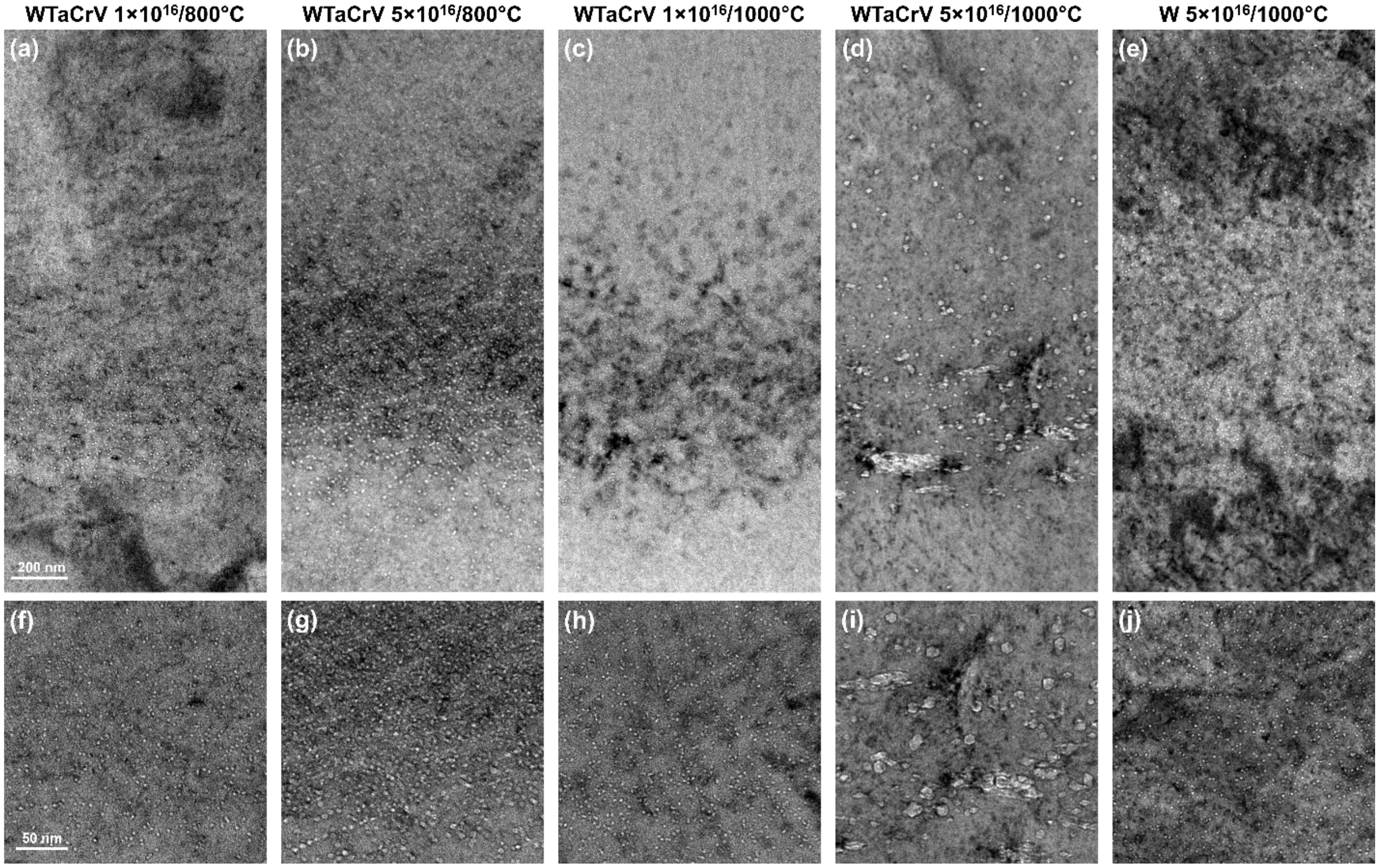

**Fig. 3.** Overfocused BF-TEM images of the He-bubble microstructure in the vicinity of the He-peak region in irradiated WTaCrV HEA (a–d) under various conditions (as indicated above the images) and in W (e), along with higher-magnification images of the He-peak region (f–j).

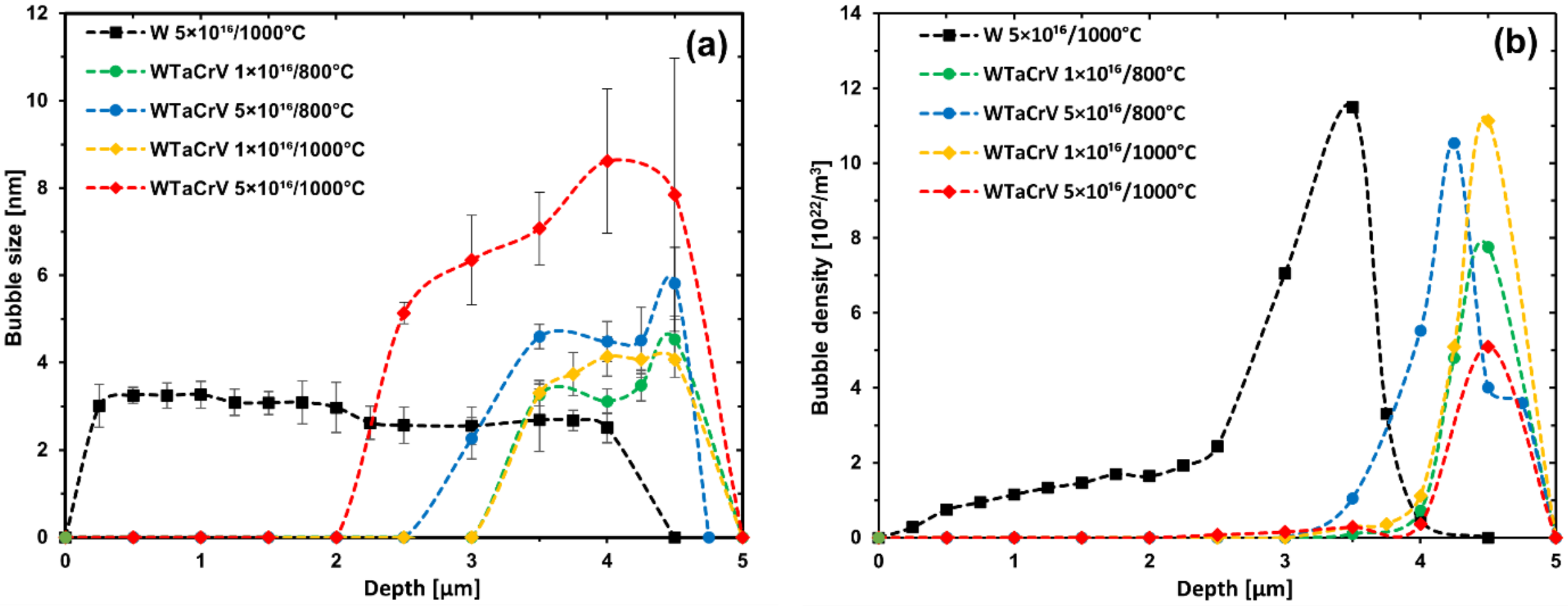

**Fig. 4.** Average He bubble size (a) and bubble number density (b) as a function of depth below the surface in He-irradiated materials.

### 3.3. Irradiation defects

Figure 5 shows STEM images of the irradiated regions in W (Fig. 5(a-d)) and WTaCrV HEA (Fig. 5(e-h)). The images were acquired under strong two-beam conditions using the diffraction vector g=1-10, close to the [001] zone axis.

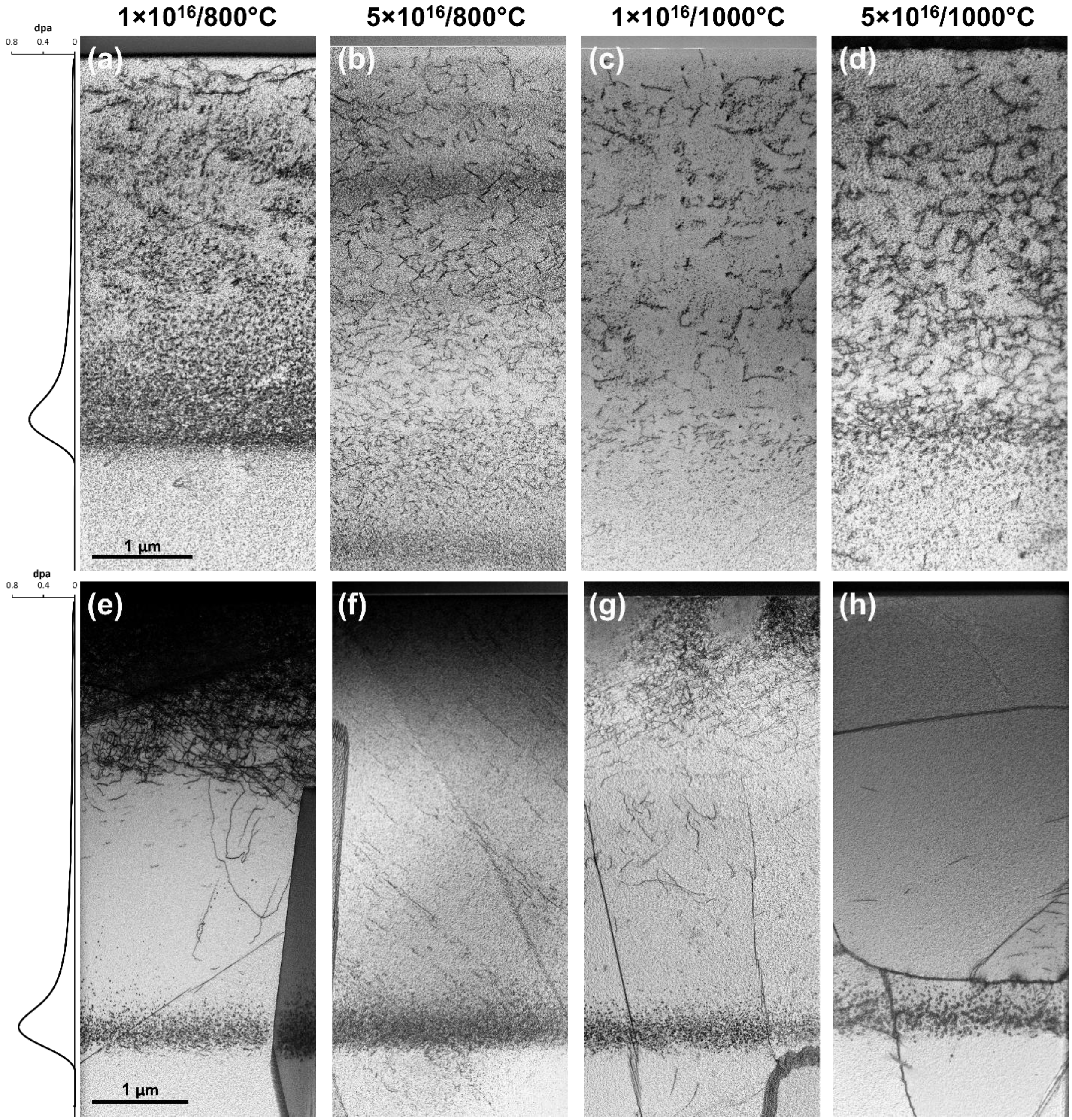

**Fig. 5.** STEM images of cross-sections of He-irradiated W (a–d) and WTaCrV HEA (e–h), acquired under strong two-beam conditions using the diffraction vector g = 1-10, close to the [001] zone axis.

In the case of W, a high number density of irradiation-induced defects was observed even at the lowest fluence used in this study ($1×10^{16}$ $cm^{-2}$), corresponding to a damage level of 0.12 dpa (Table 1). As shown in Fig. 5(a), irradiation at 800 °C resulted in the formation of a high number density of fine dislocation loops throughout the irradiated region, with the highest number density located near the damage peak. A detailed depth-resolved analysis of these defects is presented in Figure 6. In areas with lower dpa levels, TEM analysis revealed the presence of two types of dislocation loops: $½<111>$ and $<100>$. Representative examples are marked with blue and red circles in Fig. 6(b–c), respectively. In this region, $½<111>$ loops with sizes on the order of tens of nanometers predominate, although smaller $<100>$ loops are also observed. In contrast, in the peak damage region (Fig. 6(d–e)), only fine $½<111>$ loops are present, while the transformed $<100>$ loops are significantly larger. Additionally, evidence of loop interaction and coalescence into more complex dislocation networks is observed, particularly in Fig. 6(d), where a high number density of tangled dislocation lines is visible. It is important to note that increasing the He fluence to $5×10^{16}$ $cm^{-2}$ leads to a decrease in the number density of the small dislocation loops compared to the lower fluence case ($1×10^{16}$ $cm^{-2}$), despite the higher damage level. At the same time, an extensive network of tangled dislocation lines develops throughout the thickness of the irradiated layer, as visible in Fig 5(b). Similar behavior has been previously reported for high-temperature He irradiation of tungsten (e.g., [23]). The formation of dislocation networks, accompanied by a reduction in the number density of small dislocation loops, is attributed to the interaction, migration, and coalescence of highly mobile loops formed during collision cascade events. When comparing W irradiated at a lower fluence of He ($1×10^{16}$ $cm^{-2}$) at temperatures of 800°C and 1000°C, it is clearly visible that the number density of small dislocation loops significantly decreases at the higher temperature. Simultaneously, the early stages of dislocation network formation are already evident at this temperature, which is consistent with the increased mobility of defects. When the fluence is increased to $5×10^{16}$ $cm^{-2}$, the irradiated layer exhibits a significantly higher number density of tangled dislocation lines, indicating advanced development of the dislocation network.

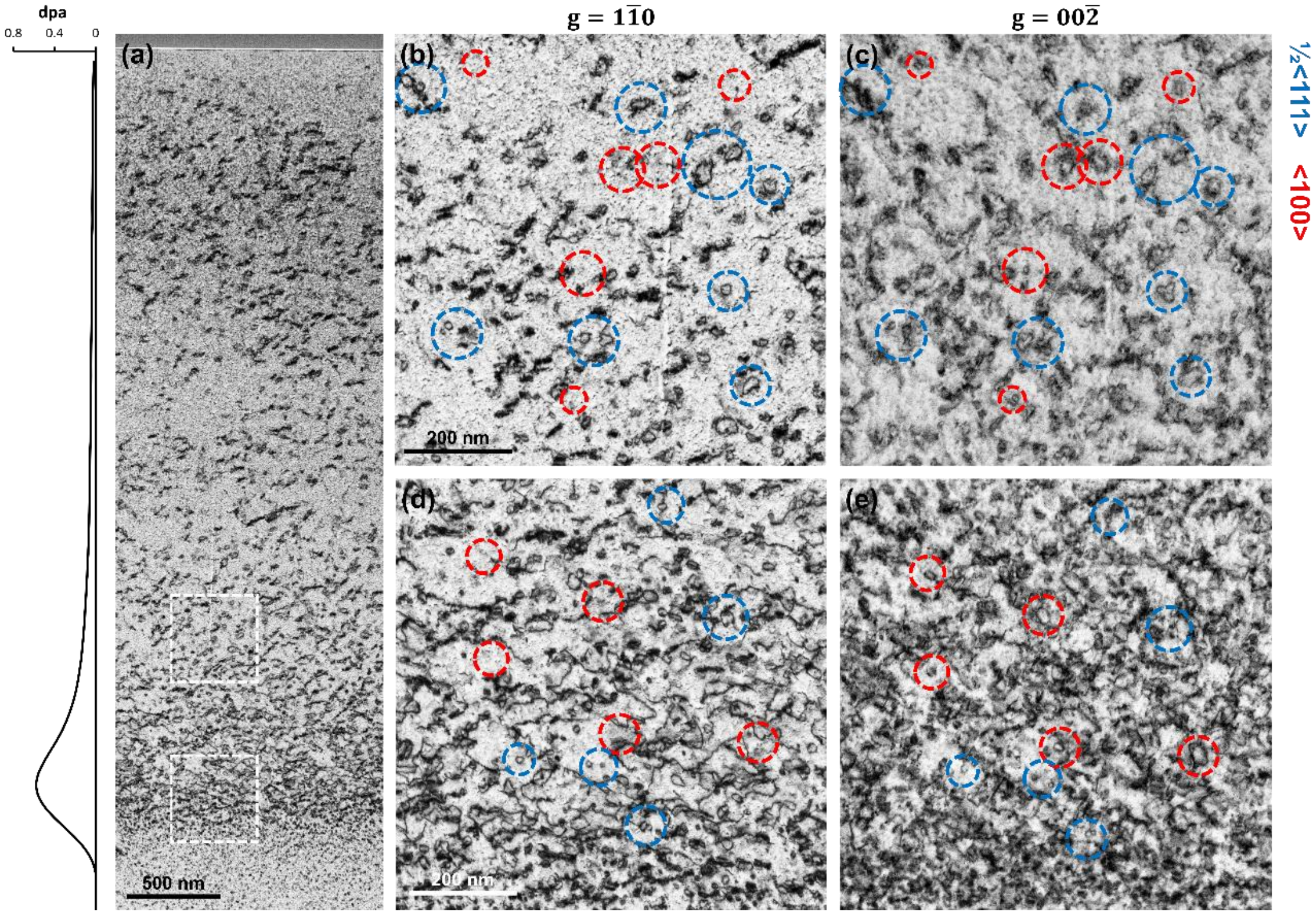

**Fig. 6.** STEM image (g = 1-10) of the irradiated layer in W irradiated with He ($1×10^{16}$ $cm^{-2}$, 800 °C) (a), together with higher-magnification images acquired from regions above the damage peak (b–c) and at the damage peak (d–e). Representative $½<111>$ and $<100>$ dislocation loops are indicated by blue and red circles, respectively.

When comparing the microstructure of the irradiated layer in W with the corresponding images obtained for the WTaCrV HEA (Fig. 5), significant differences in the irradiation response are evidentIn all cases, irradiation-induced defects in the HEA are primarily localized within the damage peak region, whereas regions with lower dpa levels remain largely free of such defects. Although some tangled dislocation lines are occasionally observed near the surface, these are pre-existing defects introduced during sample preparation rather than irradiation-induced features.

Figure 7 shows STEM images acquired from the damage peak region of WTaCrV HEA irradiated with He at 800 °C to a fluence of $1 \times 10^{16}$ $cm^{-2}$, corresponding to a damage level of 0.15 dpa. The images were acquired under strong two-beam conditions using diffraction vectors $g=1-10$ and $g=002$, enabling identification of $½<111>$ and $<100>$ dislocation loops based on the $g \cdot b$ invisibility criterion. The observations reveal a high number density of nanometric dislocation loops within the damage peak region. Analysis indicates that the majority of these loops are of the $½<111>$ type, with representative examples marked by blue circles in Fig. 7. These loops are characterized by nanometric sizes, typically in the range of 5–20 nm. In addition, a small number of $<100>$ loops are also present, marked by red circles. These loops are significantly larger than the $½<111>$ loops, reaching sizes of up to approximately 100 nm; however, their number density under these irradiation conditions remains relatively low. Increasing the fluence to $5 \times 10^{16}$ $cm^{-2}$ leads to a significant increase in the number density of dislocation loops within the damage peak region, as visible in Fig. 5(f). However, no changes in the nature of these loops are observed - the majority remain nanometric $½<111>$ loops, with only occasional larger $<100>$ loops.

Increasing the irradiation temperature to 1000 °C results in significant changes in the microstructure of the damage peak region. Figure 8 shows representative weak-beam STEM images acquired for the sample irradiated to a fluence of $1 \times 10^{16}$ $cm^{-2}$. Under these irradiation conditions, the occurrence of $<100>$ dislocation loops is clearly more pronounced. Although $½<111>$ nanometric loops (marked by blue circles) are still observed, their number density appears lower compared to the sample irradiated at 800 °C (Fig. 7). Instead, a significantly higher number of larger $<100>$ loops is observed, with sizes ranging from approximately 10 nm up to about 100 nm.

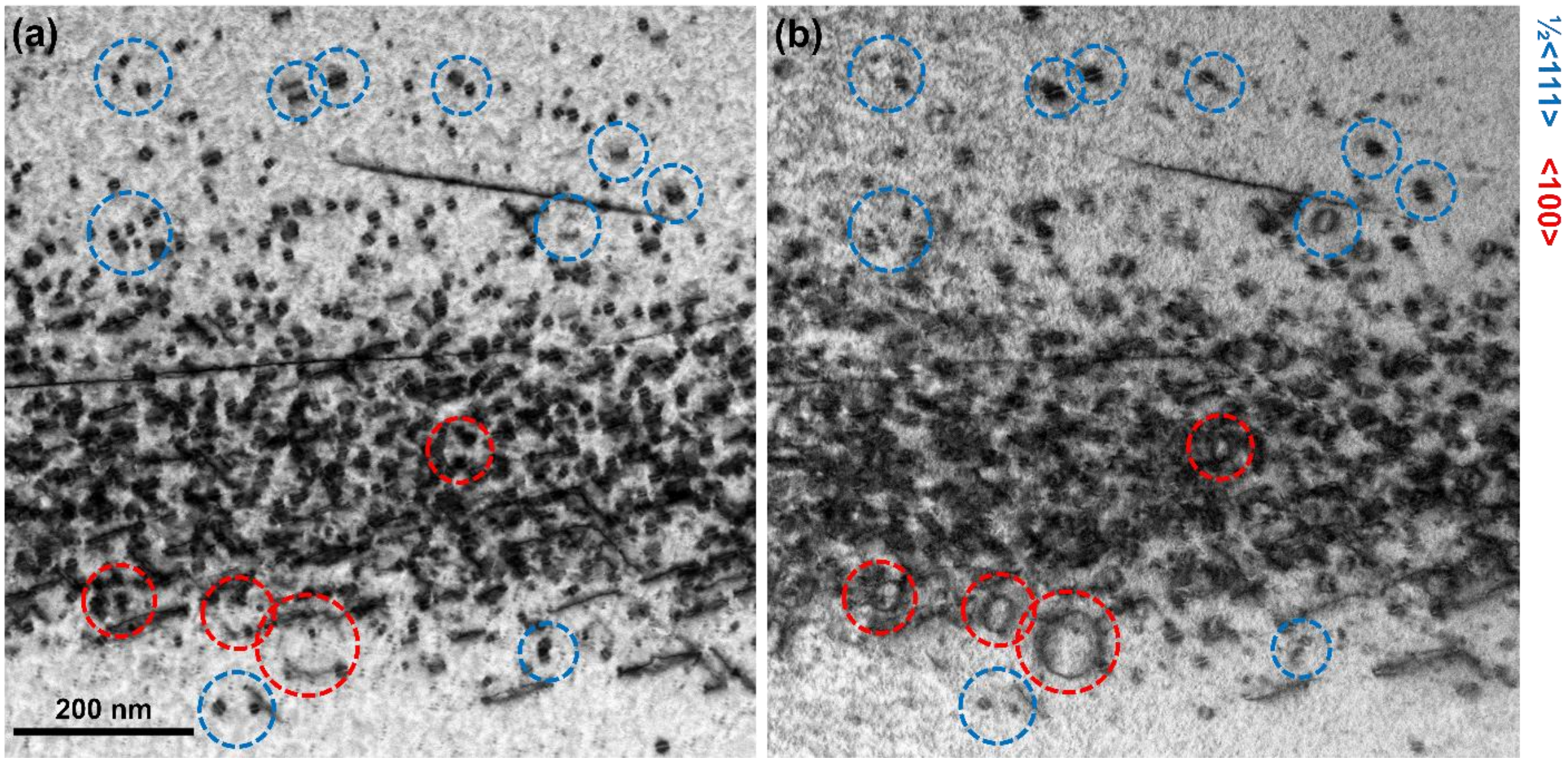

**Fig. 7.** STEM/BF images acquired in the damage peak zone for the WTaCrV HEA irradaited with the He ($1×10^{16}$ $cm^{-2}$, 800 °C) acquired under strong two-beam conditions using the diffraction vector g = 1-10 (a) and g=002 (b). Representative ½<111> and <100> dislocation loops are indicated by blue and red circles, respectively

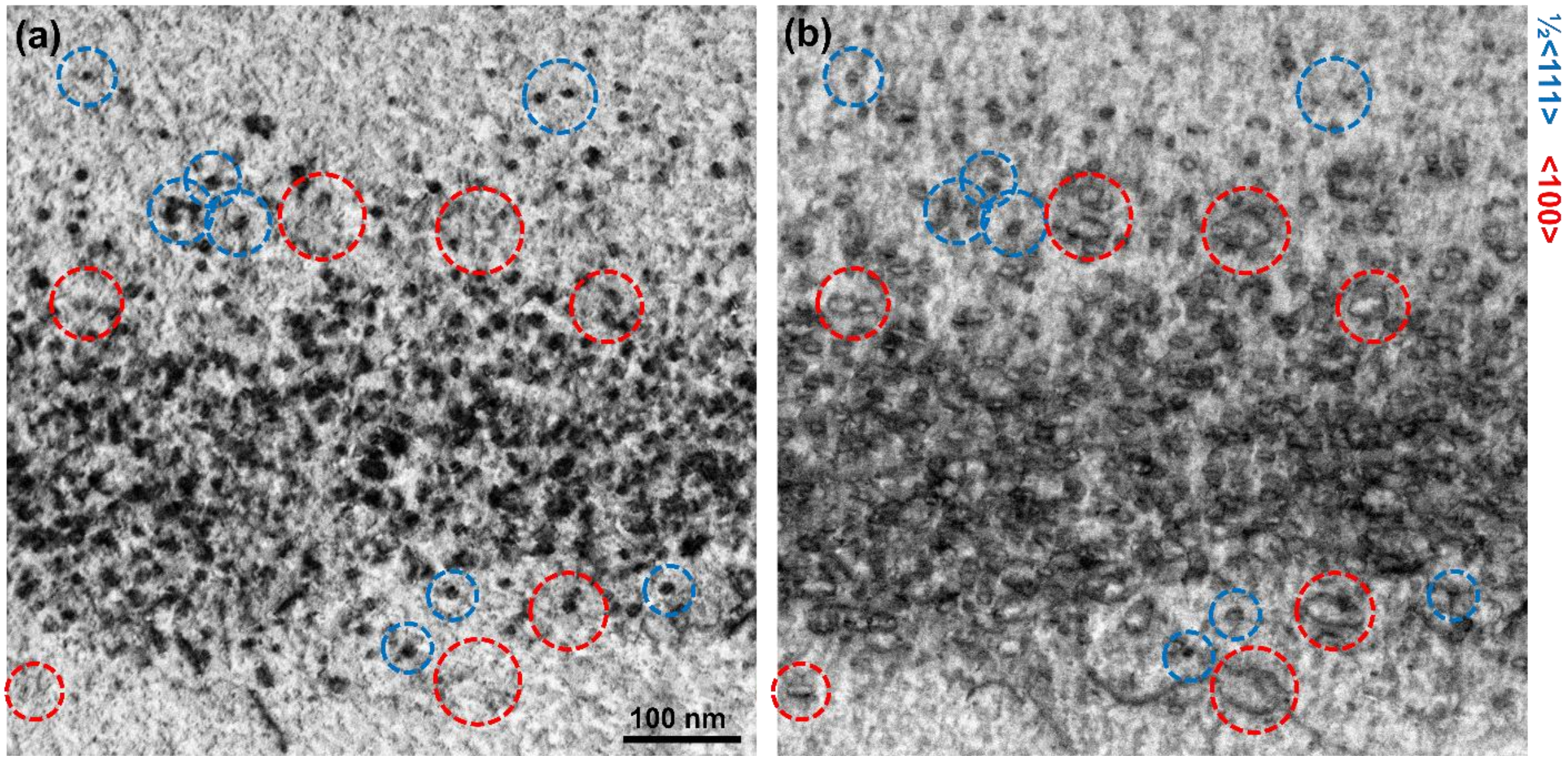

**Fig. 8.** STEM/BF images acquired in the damage peak zone for the WTaCrV HEA irradiated with the He ($1×10^{16}$ $cm^{-2}$, 1000 °C) acquired under strong two-beam conditions using the diffraction vector g = 1-10 (a) and g=002 (b). Representative ½<111> and <100> dislocation loops are indicated by blue and red circles, respectively

### 3.4. Mechanical properties

The changes in the nanomechanical properties of the investigated materials induced by He-ion irradiation were evaluated using the nanoindentation technique. Figure 9(a) presents the hardness as a function of contact depth for pristine and He-ion irradiated W. The pristine W exhibits a gradual decrease in hardness with increasing contact depth, from approximately 6.4 GPa at shallow indentation depths to 5.1 GPa at a contact depth of 800 nm, which is characteristic of the indentation size effect (ISE) [24]. He-ion irradiation resulted in a measurable increase in hardness under all irradiation conditions applied. The magnitude of the irradiation-induced hardening depended on both the irradiation temperature and ion fluence. At 800 °C, the hardness increased moderately compared with the pristine material, with the specimen irradiated to a fluence of $5×10^{16}$ $cm^{-2}$ exhibiting considerably higher hardness than that irradiated to $1×10^{16}$ $cm^{-2}$ throughout the investigated contact depth range. The most pronounced hardening was observed for the specimen irradiated at 1000 °C to a fluence of $5×10^{16}$ $cm^{-2}$, where the hardness exceeded that of pristine tungsten by approximately 3 – 4 GPa at shallow contact depths (<150 nm). Although the hardness gradually decreased with increasing contact depth for all irradiated specimens, a clear difference between the pristine and irradiated materials remained over the entire investigated depth range, confirming the persistence of irradiation-induced hardening.

Figure 9(b) shows the hardness evolution as a function of contact depth for pristine and He-ion irradiated quaternary WTaCrV HEA. Similar to tungsten, all specimens exhibited a gradual decrease in hardness with increasing contact depth due to the indentation size effect. However, the WTaCrV alloy exhibited substantially higher hardness than tungsten in both the pristine and irradiated conditions. Compared with the pristine alloy, He-ion irradiation resulted in irradiation-induced hardening under all investigated conditions. The increase in hardness was relatively small for the specimens irradiated to $1×10^{16}$ $cm^{-2}$, whereas considerably greater hardening was observed after irradiation to $5×10^{16}$ $cm^{-2}$, particularly at 1000 °C.

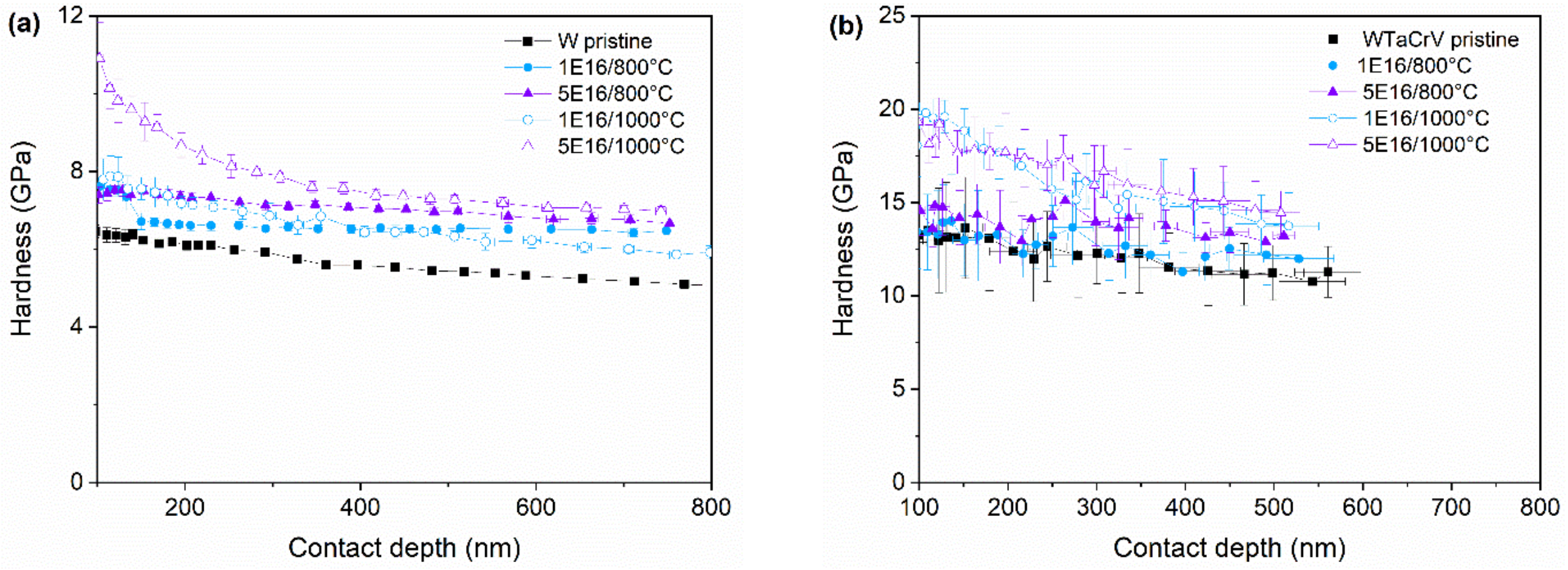

**Fig. 9.** Hardness as a function of contact depth measured by nanoindentation for He-ion irradiated W (a) and WTaCrV high-entropy alloy (b).

To quantitatively evaluate the irradiation-induced hardening, the average hardness was calculated for each condition using measurements obtained within the 100 – 400 nm contact depth range. The corresponding values are summarized in Table 3. Indentations shallower than 100 nm were excluded from the analysis because hardness values at very small indentation depths are more susceptible to uncertainties associated with surface roughness, indenter tip rounding, and the pronounced indentation size effect [24]. In tungsten, the ISE becomes increasingly significant at shallow indentation depths, resulting in an apparent increase in hardness that is not solely related to the inherent mechanical response of the material. Conversely, the upper limit of 400 nm was selected to ensure that the plastically deformed volume remained well within the He-ion irradiated layer, whose damage maximum is located at 3.5 – 4 µm, as predicted by SRIM calculations (Fig. 1). Consequently, the selected contact depth interval minimizes both near-surface measurement artefacts and the influence of the unirradiated material, providing a representative measure of the irradiation-induced hardening.

Based on the data summarized in Table 3, it is evident that the quaternary WTaCrV alloy exhibits substantially higher hardness than tungsten. The hardness of the alloy is approximately twice that of pristine W, which can be attributed to the solid-solution strengthening effect arising from the presence of multiple constituent elements in the crystal lattice of the alloy. For specimens irradiated at 800 °C, W exhibited significantly greater irradiation-induced hardening than the WTaCrV HEA. The hardness of W increased by 13.5% and 20.1% following irradiation to fluences of $1×10^{16}$ and $5×10^{16}$ $cm^{-2}$, respectively. In contrast, the corresponding hardening of the WTaCrV alloy was considerably lower, reaching only 3.0% and 11.0% under the same irradiation conditions.

A different trend was observed for irradiation performed at 1000 °C. In tungsten, the irradiation-induced hardening increased to 20.5% at a fluence of $1×10^{16}$ $cm^{-2}$ and further increased to 48.3% at $5×10^{16}$ $cm^{-2}$. In contrast, the WTaCrV alloy exhibited nearly identical hardening values for both irradiation fluences, reaching 38.3% and 39.1%, respectively. Moreover, at the higher fluence, the irradiation-induced hardening remained lower in the WTaCrV alloy than in tungsten. A particularly interesting observation is that, at 1000 °C, the hardening of the WTaCrV alloy appears to be nearly independent of ion fluence. This behavior is further supported by the very similar hardness-contact depth curves obtained for both irradiation fluences. Such a response may indicate that additional microstructural processes become active at this temperature, such as the formation of secondary precipitates or irradiation-induced elemental segregation. Although no precipitates were detected in the present study by the TEM, previous studies have suggested that Cr and V segregation may occur in this temperature range [14]. Such segregation could alter the local chemical environment and consequently influence the hardening response of the alloy.

**Table 3.** Average hardness values calculated from contact depths between 100 and 400 nm for the investigated materials, together with the corresponding irradiation-induced hardening.

| | **W** | | **WTaCrV** | |
| --- | --- | --- | --- | --- |
| **State** | Hardness [GPa] | Hardening | Hardness [GPa] | Hardening |
| **Pristine** | 6.1 ± 0.3 | - | 12.8 ± 0.5 | - |
| **$1×10^{16}$ $cm^{-2}$/800°C** | 6.9 ± 0.5 | 13.5% | 13.2 ± 0.5 | 3.0% |
| **$5×10^{16}$ $cm^{-2}$/800°C** | 7.3 ± 0.1 | 20.1% | 14.2 ± 0.6 | 11.0% |
| **$1×10^{16}$ $cm^{-2}$/1000°C** | 7.4 ± 0.4 | 20.5% | 17.7 ± 1.7 | 38.3% |
| **$5×10^{16}$ $cm^{-2}$/1000°C** | 9.0 ± 1.2 | 48.3% | 17.8 ± 0.9 | 39.1% |

### 3.5. Simulations

Figure 10 shows the residual defect configurations generated following a 50 keV primary knock-on atom (PKA) event in pure W and WTaCrV at 25 °C and 1000 °C. The atoms are colored according to their local crystallographic structure identified by Polyhedral template matching algorithm, while the local atomic shear strain is superimposed to highlight the regions of severe lattice distortion. At 25 °C, the residual defect configuration in pure W (Fig. 9(a)) exhibits a pronounced subcascade structure [25][26]. Several spatially separated defect clusters are observed, connected by regions of elevated shear strain, indicating that the residual radiation damage extends over a relatively large volume of the crystal. In contrast, the residual damage remaining after the cascade at 1000 °C is confined to a single compact defect cluster centered on the heat-spike region. No distinct residual subcascade structure is observed, while only isolated point defects remain outside the primary damage region. Furthermore, the local shear strain is concentrated within the central defect cluster, whereas the surrounding lattice exhibits only limited distortion. A significantly different defect morphology is observed in WTaCrV (Fig. 9(b)). At both temperatures, the residual damage remains localized within a compact region surrounding the heat-spike center, and no residual subcascade structure is observed. Compared with pure W, the local shear strain is more strongly concentrated within the cascade core, while only a small number of isolated defects are present outside the damaged region. Increasing the temperature from 25 °C to 1000 °C leads to a slight reduction in the residual defect population; however, the overall morphology of the residual cascade remains essentially unchanged, preserving its compact character. This behavior is consistent with the experimental observations following He irradiation, where irradiation-induced defects in WTaCrV are predominantly confined to the damage peak region. In contrast, pure W exhibits a more spatially extended defect microstructure that evolves into an extensive dislocation network with increasing irradiation temperature and fluence. At 25 °C, the damaged-atom density is 112.6 nm-3 in pure W and 177.9 nm-3 in WTaCrV. Increasing the temperature to 1000 °C reduces the number of PMT-identified defect-like atoms resulting in damaged-atom densities of 95.1 nm-3 for W and 160.4 nm-3 for WTaCrV. Thus, even after enhanced dynamic recovery at high temperature, WTaCrV retains a substantially higher local damaged-atom density than pure W, consistent with the experimentally observed localization of irradiation-induced defects near the damage peak region.

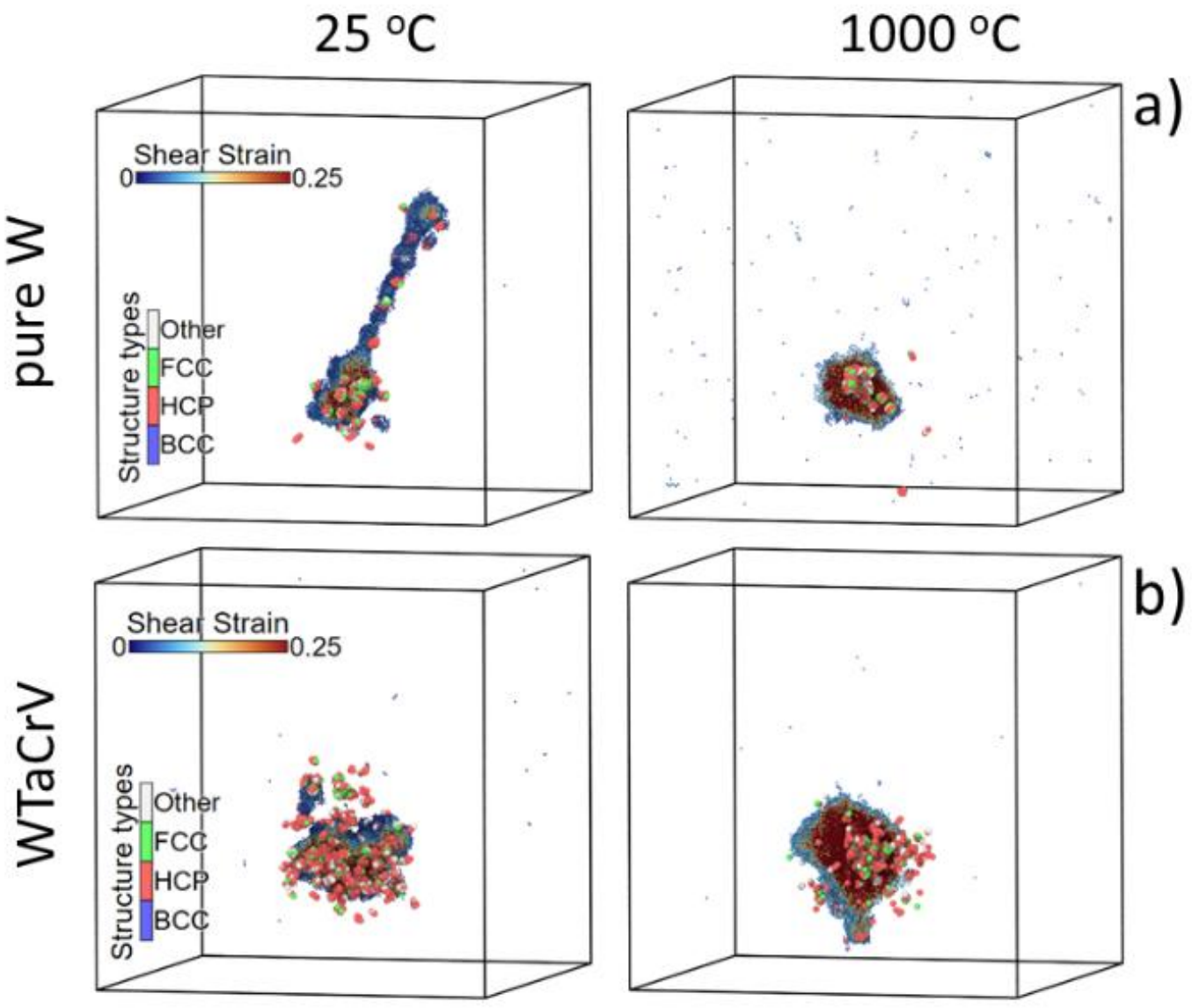

**Fig. 10.** Residual defect configurations following a 50 keV primary knock-on atom (PKA) event in (a) W and (b) WTaCrV at 25 °C and 1000 °C. W exhibits pronounced residual subcascade structures at 25 °C, whereas the residual damage becomes more localized at 1000 °C. In contrast, WTaCrV shows highly localized residual damage around the heat-spike region at both temperatures, with no distinct residual subcascade structure.

Figure 11 and 12 present the evolution of irradiation-induced defects obtained from sequential overlapping 5 keV displacement cascades in W and WTaCrV at 25 °C and 1000 °C, respectively, for accumulated damage levels of 0.05, 0.1, and 0.2 dpa. In W, relatively few isolated point defects are observed at 0.05 dpa at both temperatures. Increasing the accumulated damage to 0.1 dpa results in a pronounced increase in the population of surviving point defects and the formation of extended dislocation structures. Further irradiation to 0.2 dpa preserves this defect-rich microstructure, with well-developed dislocation configurations embedded within the surrounding population of vacancies and SIAs. The WTaCrV alloy exhibits a distinctly different damage evolution. At 25 °C, increasing the accumulated dose primarily increases the population of dispersed point defects, while the formation of extended dislocation structures remains strongly suppressed even at 0.2 dpa. At 1000 °C, however, a pronounced increase in vacancy-type defects is observed between 0.05 and 0.1 dpa, accompanied by the appearance of a limited number of dislocation structures. The high population of vacancy-type defects persists at 0.2 dpa, indicating a strong temperature dependence of cumulative defect evolution in the alloy.

In pure W, cascade overlap promotes the interaction and organization of initially isolated point defects into larger, extended dislocation structures. In contrast, at room temperature, WTaCrV retains predominantly point-like and small clustered defects and shows substantially less development of extended dislocation configurations. This behavior indicates suppression of long-range defect redistribution in the chemically complex lattice. At 1000 °C, thermally activated defect migration becomes increasingly important in WTaCrV, resulting in pronounced accumulation and/or clustering of vacancy-type defects. Thus, while chemical disorder effectively suppresses the formation of extended dislocation structures at lower temperature, elevated temperature modifies the balance between defect recombination, migration, and clustering. These atomistic observations are qualitatively consistent with the experimentally observed differences between the irradiation response of pure W and WTaCrV. TEM analysis of pure W revealed the progressive evolution from fine irradiation-induced loops toward larger and increasingly interconnected dislocation structures with increasing irradiation temperature and fluence. In WTaCrV, by contrast, irradiation-induced loops remained predominantly localized around the damage-peak region and did not develop into the extensive dislocation networks observed in pure W.

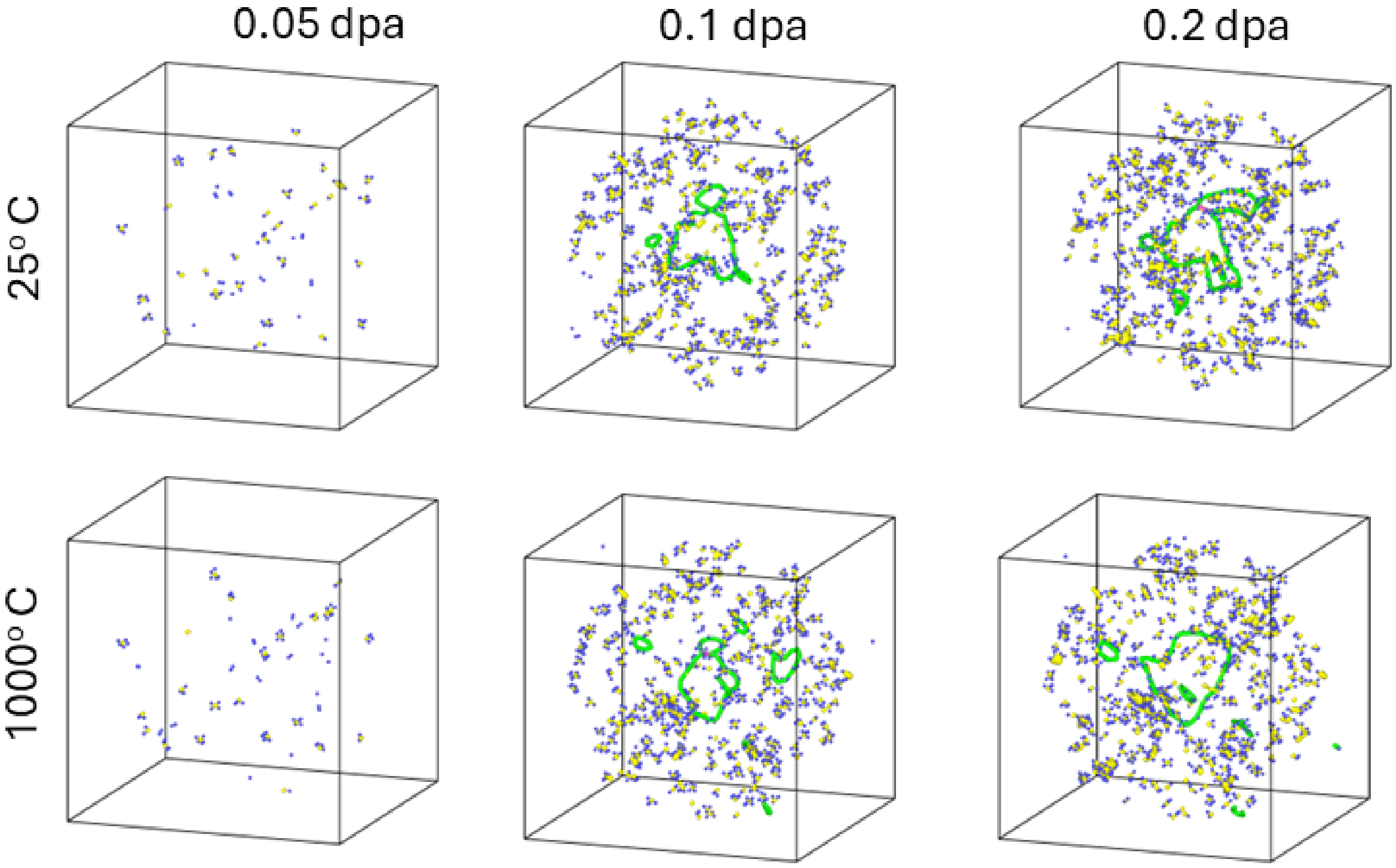

**Fig. 11.** Evolution of irradiation-induced defect structures obtained from sequential overlapping 5 keV displacement cascade simulations in pure W at 25 °C and 1000 °C for accumulated damage levels of 0.05, 0.1, and 0.2 dpa. Self-interstitial atoms (SIAs) are shown in blue, vacancies and vacancy-type defects in yellow, and dislocation structures identified in green.

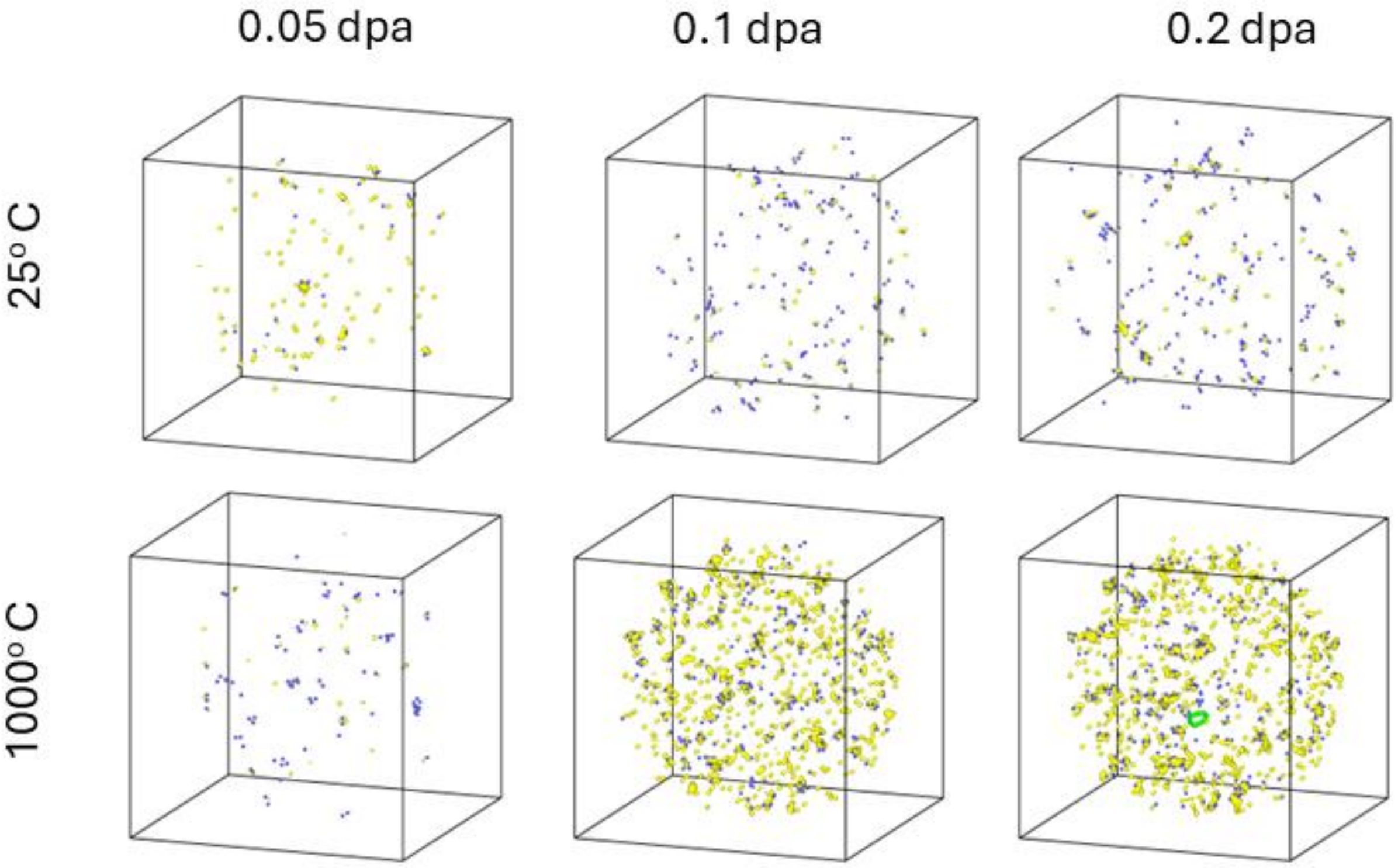

**Fig. 12.** Evolution of irradiation-induced defect structures in WTaCrV at 25 °C and 1000 °C for accumulated damage levels of 0.05, 0.1, and 0.2 dpa. Color code is the same than in Fig 10.

## 4. Discussion

Helium-induced damage represents one of the most critical degradation mechanisms in materials exposed to fusion reactor environments. Owing to its extremely low solubility in metals, implanted He readily precipitates into bubbles, whose nucleation, growth, and coalescence strongly affect the microstructural stability and mechanical performance of irradiated materials by promoting irradiation hardening, swelling, and grain-boundary embrittlement [6]. Therefore, understanding the mechanisms governing He bubble formation and evolution is essential for the development of radiation-resistant materials. One promising strategy for improving irradiation tolerance is the concept of enhanced chemical disorder, which has recently attracted considerable attention for the design of advanced plasma-facing materials [13]. Among the proposed candidates, the equimolar WTaCrV refractory high-entropy alloy has emerged as a particularly promising material owing to its exceptional resistance to irradiation-induced damage [14][17][27]. However, most studies on this alloy system have been limited to thin films produced by magnetron sputtering because of the challenges associated with fabricating bulk materials [14][16][28]. Moreover, these investigations have generally been conducted without direct comparison to tungsten or other more extensively studied materials with respect to irradiation-induced defect formation, making it difficult to assess the relative irradiation tolerance of WTaCrV alloy. To address this gap, the present work directly compares the He irradiation behavior of a bulk equimolar WTaCrV alloy with that of tungsten, the current reference material for plasma-facing applications in fusion reactors. This comparison provides new insight into the role of chemical complexity in controlling He-induced microstructural evolution under fusion-relevant irradiation conditions.

Following He irradiation, both WTaCrV and W developed nanometric He bubbles confined to the implanted region (Fig. 3). For WTaCrV alloy, at 800 °C, increasing the fluence leads to a gradual increase in bubble size while the bubbles remain isolated. This behavior suggests that bubble evolution is dominated by the continuous absorption of He atoms and irradiation-induced vacancies rather than by bubble migration and coalescence. In contrast, increasing the He ions fluence during the irradiation at 1000 °C results in extensive bubble coalescence in WTaCrV, producing large faceted bubbles and elongated cavities (Fig. 3(d)). These observations suggest that increasing temperature and He concentration can drive the bubbles toward a growth regime in which the contribution of vacancy-mediated growth becomes increasingly significant [29]. On the other hand, in the case of W irradiated at the same conditions ($5×10^{16}$ $cm^{-2}$/1000°C) only fine, isolated bubbles were found (Fig. 3(e)). This behavior appears counterintuitive, as chemically complex alloys are generally expected to suppress defect migration owing to severe lattice distortion [30]. A similar behavior was observed in our previous study on the thermal evolution of He bubbles in an equimolar WTaCrV alloy during in-situ TEM heating [17]. In that work we showed that, the bubble morphology remained unchanged up to 800 °C, whereas pronounced bubble coarsening via migration and coalescence occurred at 1000 °C. The present results indicate that a similar transition takes place during high-temperature He irradiation. The observed phenomenon is particularly relevant from the viewpoint of plasma-facing applications. While a high number density of fine He bubbles generally has a limited effect on the mechanical performance of the material, the coalescence of neighboring bubbles into larger cavities can significantly degrade its mechanical properties [31]. Large cavities generate higher local stress concentrations, promote crack initiation and grain-boundary embrittlement, and contribute more significantly to irradiation-induced swelling. Consequently, such microstructural evolution is generally associated with more severe material degradation than the formation of fine, isolated He bubbles. Although the WTaCrV alloy has been reported to exhibit excellent resistance to irradiation-induced defect formation over a wide range of irradiation conditions, the present results suggest that, under sufficiently high temperatures and He concentrations, the beneficial effect of chemical complexity may be partially diminished by accelerated bubble coarsening. This, in turn, raises concerns regarding the applicability of this material under fusion-relevant conditions, particularly at temperatures exceeding 800 °C.

An interesting difference between the investigated materials is the depth distribution of He bubbles (Fig. 4). In W, bubbles are observed throughout nearly the entire implanted region, whereas in WTaCrV, their formation is largely confined to the vicinity of the He concentration peak predicted by SRIM. This difference suggests that stable He bubble nucleation in the WTaCrV alloy requires a higher local He concentration than in W. Recent atomistic simulations by Chen et al. [32] showed that WTaCrV exhibits a substantially higher migration barrier for interstitial He than W. The calculated migration barrier in WTaCrV (0.65 eV) is nearly an order of magnitude higher than that in W (0.06 eV), indicating significantly reduced He diffusivity in the alloy. The resulting lower He mobility is expected to limit the redistribution and aggregation of He, thereby suppressing the formation of stable bubbles at lower local He concentrations. Although the reduced He mobility in WTaCrV suppresses the initial nucleation of stable bubbles, once a sufficiently high local He concentration is reached, bubble evolution appears to become dominated by thermally activated migration and coalescence rather than by He diffusion. This interpretation is consistent with our previous studies, which demonstrated that bubble coarsening at 1000 °C is predominantly controlled by migration and coalescence mechanism [17]. At 1000 °C, the bubble morphology at the lower fluence remains similar to that observed at 800 °C. In contrast, increasing the fluence to $5 \times 10^{16}$ $cm^{-2}$ results in pronounced bubble coalescence, accompanied by the formation of large, faceted bubbles and elongated cavities. These observations suggest that, once the local He concentration becomes sufficiently high, the reduced He mobility in WTaCrV no longer prevents bubble growth but instead leads to the accumulation of He within a more localized region, where thermally activated bubble migration and coalescence promote the formation of larger cavities.

On the other hand, the TEM observations reveal a fundamentally different evolution of irradiation-induced dislocation structures in W compared to the WTaCrV alloy. In W, irradiation produces a spatially extended defect population that readily evolves from fine dislocation loops into an interconnected dislocation network at higher fluences and temperatures (Fig. 5). In contrast, the dislocation loops formed in WTaCrV remain strongly localized around the damage peak under all investigated conditions. These differences are consistent with the atomistic simulations (Fig. 11 and Fig. 12), which reveal distinct residual defect configurations following individual displacement cascades and different defect evolution under sequentially overlapping cascades. In pure W, the formation of extended dislocation structures is observed with increasing accumulated damage, whereas in WTaCrV, the defect population remains predominantly point-like and clustered, even at 0.2 dpa at 25 °C. Furthermore, the residual damage following a single cascade is more spatially extended in pure W, whereas in WTaCrV the defects remain concentrated in the central region of the cascade, resulting in a higher local density of damaged atoms. These results suggest that chemical complexity affects the spatial redistribution and organization of irradiation-induced defects, limiting the development of extended dislocation structures in WTaCrV. At 1000 °C, the simulations reveal an increased accumulation of vacancy-type defects in the alloy, indicating that elevated temperature modifies the evolution of the residual defect population. Thus, the suppression of extended dislocation structures in WTaCrV cannot be attributed solely to a reduction in the total number of surviving defects, but rather reflects differences in their spatial distribution and organization during irradiation. This interpretation is further supported by the molecular dynamics results of Fedorov et al. [33], who reported a higher prevalence of isolated point defects and a significantly reduced formation of extended dislocation structures in WTaCrV compared to pure W. The authors attributed this behavior to the more frequent splitting of collision cascades in the alloy, which promotes a more distributed dissipation of the PKA energy, as well as to the preferential accommodation of interstitials by the lighter Cr and V atoms. These mechanisms can hinder the local clustering of point defects required for the nucleation and growth of dislocation structures.

In W, a high number density of fine dislocation loops was observed already at a fluence of $1 \times 10^{16}$ $cm^{-2}$ and a temperature of 800 °C, indicating that a significant fraction of the point defects generated in displacement cascades survive and subsequently evolve through thermally activated processes. The decrease in the number density of small loops with increasing temperature and fluence, accompanied by the formation of tangled dislocation structures, suggests that loop migration and interaction become increasingly important under these conditions. Mobile loops can interact with each other and with pre-existing defects, resulting in loop coalescence, growth, and the formation of extended dislocation networks. Similar behavior was reported for W by Li et al. [23], who showed using in-situ TEM irradiation experiments that, with increasing He fluence at 700 °C, the defect structure evolved from nanometric dislocation loops to a more developed dislocation network at higher fluences. This evolution was mainly attributed to interactions between the irradiation-induced loops.

A considerably different evolution of irradiation-induced defects was observed in the WTaCrV HEA. At 800 °C, the microstructure is dominated by fine $½<111>$ dislocation loops, while $<100>$ loops occur only occasionally. More importantly, increasing the fluence from $1 \times 10^{16}$ to $5 \times 10^{16}$ $cm^{-2}$ substantially increases the loop number density without producing a comparable transition toward larger loops or an interconnected dislocation network, as observed in W (Fig. 5). With increasing temperature to 1000 °C, a higher fraction of $<100>$ dislocation loops can be observed. Their formation most likely results from the interaction of two variants of $½<111>$ dislocation loops. In BCC materials, $<100>$ loops can form through the reaction of two $½<111>$ loops according to the following reaction: $½[111] + ½[-1-11] \rightarrow [001]$ [23][34]. Despite the increase in temperature and fluence, the loops observed in WTaCrV remain strongly localized around the damage peak, with no significant development of extended dislocation structures outside this region. This suggests that the accumulation and subsequent evolution of irradiation-induced defects in WTaCrV are more limited than in W.

The atomistic simulations provide further insight into the mechanisms responsible for the different defect evolution observed experimentally in W and WTaCrV. In W, the residual damage exhibits a pronounced subcascade structure at 25 °C, indicating that irradiation-induced defects remain distributed over a relatively large volume. At 1000 °C, this structure becomes more compact, consistent with enhanced thermally activated defect migration and recombination. In contrast, WTaCrV exhibits a compact residual defect configuration at both temperatures, with the local shear strain strongly concentrated within the cascade core. This indicates that the spatial redistribution of irradiation-induced defects is more limited in the WTaCrV alloy. This behavior can be related to the modified defect migration and recombination kinetics in the complex WTaCrV lattice. Previous studies have shown that the similar mobilities of vacancies and interstitial atoms in HEAs can promote vacancy - interstitial recombination, thereby reducing the accumulation of irradiation-induced defects [13][35]. At the same time, the reduced mobility of interstitial defects suppresses their long-range migration and clustering, limiting the formation and growth of large dislocation loops [36]. This behavior differs from that of W, where the pronounced difference in the mobility of vacancies and interstitials facilitates their clustering and the formation of dislocation loops [37][38]. The present simulations are consistent with this, as the residual damage in WTaCrV remains concentrated within a compact region even at 1000 °C, whereas W exhibits a more pronounced spatial redistribution of the cascade damage.

The differences in dislocation evolution are also reflected in the nanoindentation results. At 800 °C, W exhibits greater irradiation-induced hardening than WTaCrV, despite the substantially higher absolute hardness of the latter (Table 3). This behavior is consistent with the high number density of irradiation-induced dislocation loops observed in W, which provide effective barriers to dislocation motion. In WTaCrV, in contrast, dislocation loops are predominantly confined to the damage peak region, while the surrounding matrix remains free of irradiation-induced defects. At 1000 °C, however, the difference between the two materials changes substantially. In W, the formation and growth of larger dislocation structures increase the resistance to plastic deformation, while the particularly pronounced hardening at the highest fluence is consistent with the formation of a dense interconnected dislocation network. Interestingly, the WTaCrV alloy also exhibits pronounced irradiation-induced hardening at 1000 °C, with nearly identical hardening levels at the two investigated fluences. This suggests that the loop number density alone does not determine the mechanical response of the alloy. One possible explanation for this behavior is the formation of additional precipitates during the irradiation process. Although the presence of such precipitates could not be confirmed by TEM in the present study, previous investigations of WTaCrV using atom probe tomography have reported the formation of nanoscale Cr- and V-rich precipitates under irradiation at elevated temperatures [14]. The formation of such precipitates during the present irradiation cannot therefore be excluded and may contribute to the observed hardening of the WTaCrV alloy at 1000 °C.

Overall, the present results indicate that the enhanced irradiation tolerance of WTaCrV is primarily associated with the suppression of long-range defect redistribution and their evolution into larger defect structures, as observed in W. The chemical complexity of the alloy promotes defect recombination and limits the migration of interstitial defects, resulting in a more localized residual damage structure and restricting the development of large dislocation loops and extended dislocation networks. At the same time, the pronounced bubble coalescence observed at 1000 °C and the increased irradiation-induced hardening suggest that the beneficial effects of chemical complexity may be partially offset at elevated temperatures by thermally activated microstructural processes.

## 5. Conclusions

The irradiation response of bulk equimolar WTaCrV HEA was investigated and directly compared with W under He-ion irradiation at 800 and 1000 °C. The main conclusions are as follows:

- WTaCrV exhibits a distinct evolution of He bubbles compared with W. In the alloy, bubbles were predominantly localized around the region of maximum He concentration, whereas in W they were distributed over a considerably broader depth range. At 800 °C, increasing He fluence in WTaCrV mainly resulted in bubble growth while the bubbles remained isolated. In contrast, at 1000 °C, pronounced bubble coalescence occurred, leading to the formation of larger faceted bubbles and elongated cavities.
- The formation and evolution of irradiation-induced dislocation structures are strongly suppressed in WTaCrV. In W, increasing temperature and He fluence resulted in the evolution from fine dislocation loops to larger interconnected dislocation structures. In WTaCrV, the loops remained predominantly localized around the damage peak, with no significant development of larger dislocation structures. The alloy was dominated by fine $1/2<111>$ loops, with an increased contribution of $<100>$ loops at 1000 °C.
- The irradiation-induced hardening reflects the different evolution of defect structures in the two materials. At 800 °C, W exhibited stronger irradiation-induced hardening, consistent with the formation of a high number density of irradiation-induced dislocation loops. At 1000 °C, the hardening of W increased substantially with fluence, whereas WTaCrV exhibited a pronounced but nearly fluence-independent increase in hardness. The latter response indicates that the mechanical response of WTaCrV cannot be attributed solely to the observed dislocation loop number density, and additional irradiation-induced microstructural changes may contribute.
- The irradiation tolerance of WTaCrV is strongly temperature dependent. The suppression of long-range defect redistribution and the limited evolution of dislocation structures demonstrate the beneficial effect of chemical complexity on defect accumulation. However, the pronounced bubble coalescence and irradiation-hardening at 1000 °C indicate that these benefits can be partially offset by thermally activated microstructural processes at elevated temperatures.

## Acknowledgements

This research was financially supported by the National Science Centre, Poland under the SONATA 19 grant No. 2023/51/D/ST11/00288. Research was funded through the European Union Horizon 2020 research and innovation program under Grant Agreement No. 857470 and from the European Regional Development Fund under the program of the Foundation for Polish Science International Research Agenda PLUS, grant No. MAB PLUS/2018/8, and the initiative of the Ministry of Science and Higher Education 'Support for the activities of Centers of Excellence established in Poland under the Horizon 2020 program' under agreement No. MEiN/2023/DIR/3795.

## Declaration of competing interest

The authors declare that they have no known competing financial interests or personal relationships that could have appeared to influence the work reported in this paper.

## Credit author statement

D. Kalita: Conceptualization, Methodology, Validation, Formal analysis, Investigation, Resources, Data curation, Writing – Original Draft, Visualization, Supervision, Funding acquisition; K. Mulewska: Investigation, Writing – Review & Editing, M. Fedorov: Investigation, Writing – Original Draft; G. Schoumacher: Investigation, B. Tyburska-Pueschel: Investigation, Writing – Review & Editing, F.J. Dominguez-Gutierrez: Investigation, Writing – Review & Editing, I. Jóźwik: Project administration, Writing – Review & Editing

## Data availability

Data will be made available on request.